\documentclass[sigconf,screen,nonacm,balance=false]{acmart}

\usepackage{multirow}
\usepackage{bm}
\usepackage{colortbl}
\usepackage{enumitem}
\usepackage[english]{babel}
\usepackage{needspace}
\author{Jujia Zhao}
\email{zhao.jujia.0913@gmail.com}
\affiliation{%
  \institution{Leiden University}
  \city{Leiden}
  \country{The Netherlands}
}

\author{Xinyu Lin}
\email{xylin1028@gmail.com}
\affiliation{%
  \institution{National University of Singapore}
  \country{Singapore}
}

\author{Suzan Verberne}
\email{s.verberne@liacs.leidenuniv.nl}
\affiliation{%
  \institution{Leiden University}
  \city{Leiden}
  \country{The Netherlands}
}

\author{Zhaochun Ren}
\email{z.ren@liacs.leidenuniv.nl}
\affiliation{%
  \institution{Leiden University}
  \city{Leiden}
  \country{The Netherlands}
}

\renewcommand{\shortauthors}{Zhao et al.}

\title[Generalizable Generative Recommendation with Relationship-Aware Code Indices]{Generalizable Generative Recommendation with Relationship-Aware Code Indices}

\begin{document}
\raggedbottom

\begin{abstract}
Generative recommendation casts item retrieval as sequence generation, often representing each item as a semantic identifier (SID) composed of discrete codes from learned codebooks.
Within each codebook, proximity between code embeddings provides a basis for identifying related codes.
However, standard supervision and decoding overlook these local relationships, limiting information sharing across related codes.
In this paper, we propose GenGR, a framework that constructs relationship-aware code indices and incorporates their local neighborhoods into supervision and decoding for improved generalization.
Specifically, geometry-guided reindexing constructs these indices by ordering codes within each codebook so that index differences serve as a local proxy for embedding proximity, enabling efficient neighborhood construction.
Building on these indices, neighborhood supervision assigns distance-based target weights to related codes while retaining the exact code as the primary target.
Adaptive neighborhood decoding uses the same indices to redistribute next-code probabilities before beam expansion, with stronger adjustments when predictions are uncertain.
Experiments on three public benchmarks demonstrate improved ranking performance over the compared baselines.
Further evaluation shows consistent gains over the evaluated generative baselines on unseen transitions between items observed during training.
\end{abstract}

\maketitle
\ifdefined\pdfinfo
  \pdfinfo{/Author (Jujia Zhao, Xinyu Lin, Suzan Verberne, Zhaochun Ren)}
\fi

\section{Introduction}
\label{sec:introduction}

Generative recommendation casts item retrieval as sequence generation, providing a scalable way to use the sequence modeling capabilities of language models for recommendation~\cite{geng2022recommendation,rajput2023recommender}.
A common approach represents each item by a semantic identifier (SID), a short sequence of discrete codes obtained by quantizing item representations with learned codebooks~\cite{rajput2023recommender}.
Each code indexes an embedding in its corresponding codebook.
Given a user's interaction history, the model autoregressively generates the next item's SID and maps it to an item.

Existing studies advance generative recommendation by improving item representations, training objectives, and generation strategies.
For item representation, methods construct informative identifiers from semantic and collaborative signals~\cite{rajput2023recommender,wang2024letter,zheng2024adapting}.
During training, joint optimization aligns item tokenization with recommendation objectives to improve target prediction~\cite{liu2024end}.
For generation, parallel prediction produces multiple SID codes simultaneously to reduce sequential decoding steps~\cite{hou2025rpg}.
These studies primarily focus on constructing informative item identifiers and improving their generation.
However, standard supervision and decoding overlook local relationships among codes within each codebook, limiting information sharing across related codes.
Specifically, one-hot supervision assigns target weight only to the observed code, while beam-search scoring evaluates code extensions without explicitly combining support from codes with nearby embeddings.
As a result, the local relationships captured by code embeddings remain underused in learning and generation, limiting their role in generalization from observed interactions.

To address this limitation, we consider organizing code indices according to local embedding proximity.
Since these indices specify both training targets and decoding candidates, incorporating proximity into their ordering would provide a common structural basis for designing supervision and decoding around local code relationships.
Related codes could then be identified through simple index differences, making their neighborhoods readily accessible without storing pairwise embedding similarities or repeatedly computing embedding distances.
This motivates the central research question: how can code indices be organized and used to make local codebook relationships support more generalizable recommendation?

In this paper, we propose \textbf{GenGR}, a framework that constructs \emph{relationship-aware code indices} and incorporates their local neighborhoods into supervision and decoding to improve generalization in generative recommendation.
Specifically, \emph{geometry-guided reindexing} constructs these indices by ordering codes within each codebook so that index differences serve as a local proxy for embedding proximity, while preserving item--codeword assignments.
Using these indices, \emph{neighborhood supervision} distributes target weights across related codes while retaining the exact code as the primary target.
During inference, \emph{adaptive neighborhood decoding} uses the same indices to redistribute next-code probabilities before beam expansion, with stronger adjustments when predictions are uncertain.

Under a unified full-ranking protocol on three public benchmark datasets, GenGR improves ranking performance over the compared baselines.
Evaluations on unseen transitions further show consistent gains over the evaluated generative baselines when the last history item and target item each occur in training but their ordered transition does not.

Our contributions are threefold:
\begin{itemize}[leftmargin=*]
    \item We propose using code indices to incorporate local codebook relationships into generative recommendation for improved generalization.  
    \item We propose GenGR, which constructs relationship-aware code indices through geometry-guided reindexing and incorporates index-based neighborhoods into neighborhood supervision and adaptive neighborhood decoding.
    \item Experiments on three public benchmarks demonstrate improved ranking performance, including consistent gains over the evaluated generative baselines on unseen transitions between items observed during training.
    Ablation studies further support the contribution of each component.
\end{itemize}
\section{Related Work}
\label{sec:related_work}

\subsection{Generative Recommendation}

Generative retrieval methods, including DSI and NCI, generate document identifiers directly~\cite{tay2022transformer,wang2022neural}.
In recommendation, P5 unifies tasks in a text-to-text framework~\cite{geng2022recommendation}, while HSTU models large-scale action histories through sequential transduction~\cite{zhai2024actions}.
Within SID-based recommendation, one major line of work focuses on constructing informative item identifiers.
TIGER quantizes item content into SIDs~\cite{rajput2023recommender}, while SEATER learns tree-structured identifiers through contrastive objectives over hierarchy and token relationships~\cite{si2024generative}.
LETTER introduces collaborative alignment and code diversity into tokenization~\cite{wang2024letter}, while ActionPiece merges contextual item-feature patterns within and across actions~\cite{hou2025actionpiece}.

Existing studies also improve identifier generation through training objectives and decoding strategies.
LC-Rec aligns quantized item indices with language and collaborative semantics through auxiliary tuning tasks~\cite{zheng2024adapting}, while IDGenRec jointly learns textual identifiers and a generative recommender~\cite{tan2024idgenrec}.
LETTER introduces a ranking-guided generation loss, while ETEGRec alternates tokenizer and recommender optimization with recommendation-oriented alignment objectives~\cite{wang2024letter,liu2024end}.
RPG predicts long identifiers in parallel and searches a graph connecting similar identifiers during decoding~\cite{hou2025rpg}.
Complementing these advances in identifier construction and generation, our work organizes code indices to make local codebook relationships accessible to supervision and decoding.

\subsection{Generalization in Recommendation}

Recommendation models share information across related items and histories to learn from limited interactions.
LightGCN aggregates collaborative information over user--item graph neighborhoods~\cite{he2020lightgcn}.
CL4SRec applies contrastive learning to augmented sequences~\cite{xie2022contrastive}.
CoSeRec uses item correlations for sequence augmentation~\cite{liu2021contrastive}, while DuoRec pairs sequences sharing a target item for contrastive learning~\cite{qiu2022contrastive}.
For SID-based recommendation, Ding et al.~\cite{ding2026generalize} find that item-level generalization often arises from token-level memorization, highlighting information reuse across items through shared tokens.

Information sharing also extends to target distributions.
Label smoothing mixes hard and uniform targets~\cite{szegedy2016rethinking,muller2019label}, while distillation uses teacher predictions~\cite{hinton2015distilling}.
In ordinal regression, distance-based soft targets encode relationships among ordered categories~\cite{diaz2019soft}.
For recommendation, SoftRec combines hard item labels with soft targets derived from item priors, user neighborhoods, or teacher predictions~\cite{cheng2021soft}.
CSRec combines one-hot labels with confident teacher-generated soft labels~\cite{wu2024confident}.
However, these item- and sequence-level approaches do not directly specify how to share supervision and predictive support among distinct SID codes during autoregressive generation.

Within generative recommendation, recent studies explore code-level supervision and identifier structure.
LOHRec explores code-level label smoothing and hierarchical code-distribution distillation from an LLM-based recommender~\cite{xie2025lohrec}.
TopoGR uses binary SIDs and incorporates Hamming geometry into input features, soft targets, and candidate reranking~\cite{zheng2026topogr}.
However, LOHRec's smoothing does not distinguish code proximity and its distillation requires an LLM teacher, while TopoGR's reranking cannot influence which items enter the initial candidate pool.
GenGR instead constructs relationship-aware code indices that reflect local embedding proximity while preserving item--codeword assignments, enabling lightweight neighborhood construction through index distances.
It uses these indices to derive supervision directly from code proximity and adaptively redistribute next-code probabilities before beam expansion, allowing neighborhood support to guide candidate generation.

\section{Preliminaries}
\label{sec:preliminaries}

Generative recommendation formulates next-item recommendation as sequence generation~\cite{rajput2023recommender}.
Let $\mathcal{U}$ and $\mathcal{I}$ denote the sets of users and items, respectively.
For a user $u\in\mathcal{U}$, the observed interaction history of length $T$ is $\mathcal{H}_u=(i_1,\ldots,i_T)$, and the task is to recommend the next item $i_{T+1}\in\mathcal{I}$.
Each item $i\in\mathcal{I}$ is represented by a semantic identifier (SID)
\begin{equation}
    \mathbf{c}_i=(c_i^1,\ldots,c_i^M),
    \qquad c_i^m\in\{0,\ldots,K-1\},
\end{equation}
where $M$ is the number of SID positions, each corresponding to one codebook level, and $K$ is the codebook size.

Given $\mathcal{H}_u$, a generator parameterized by $\theta$ autoregressively models the probability of the target SID according to
\begin{equation}
    p_\theta(\mathbf{c}_{i_{T+1}}\mid\mathcal{H}_u)
    =\prod_{m=1}^{M}
    p_\theta(c_{i_{T+1}}^m
    \mid\mathcal{H}_u,\mathbf{c}_{i_{T+1}}^{<m}),
    \label{eq:autoregressive_generation}
\end{equation}
where $\mathbf{c}_{i_{T+1}}^{<m}=(c_{i_{T+1}}^1,\ldots,c_{i_{T+1}}^{m-1})$ is the SID prefix preceding position $m$.
Standard generative training minimizes the negative log-likelihood of the target SID,
\begin{equation}
    \mathcal{L}_{\mathrm{AR}}
    =-\sum_{m=1}^{M}
    \log p_\theta(c_{i_{T+1}}^m
    \mid\mathcal{H}_u,\mathbf{c}_{i_{T+1}}^{<m}).
    \label{eq:autoregressive_loss}
\end{equation}

This objective is equivalent to cross-entropy with a one-hot target at each SID position.

In standard autoregressive inference, the sequence log-likelihood defines the score of each candidate item,
\begin{equation}
    s_\theta(i\mid\mathcal{H}_u)
    =\sum_{m=1}^{M}
    \log p_\theta(c_i^m\mid\mathcal{H}_u,\mathbf{c}_i^{<m}),
\end{equation}
and the goal is to retrieve the $K_{\mathrm{rec}}$ highest-scoring items.
A prefix tree (trie) constructed from item SIDs restricts decoding to prefixes that lead to valid item identifiers~\cite{decao2021autoregressive,hua2023index}.
Beam search operates under these constraints to approximate the highest-scoring sequences without enumerating all items.

\section{Method}
\label{sec:method}

\begin{figure*}[t]
    \centering
    \includegraphics[width=\textwidth]{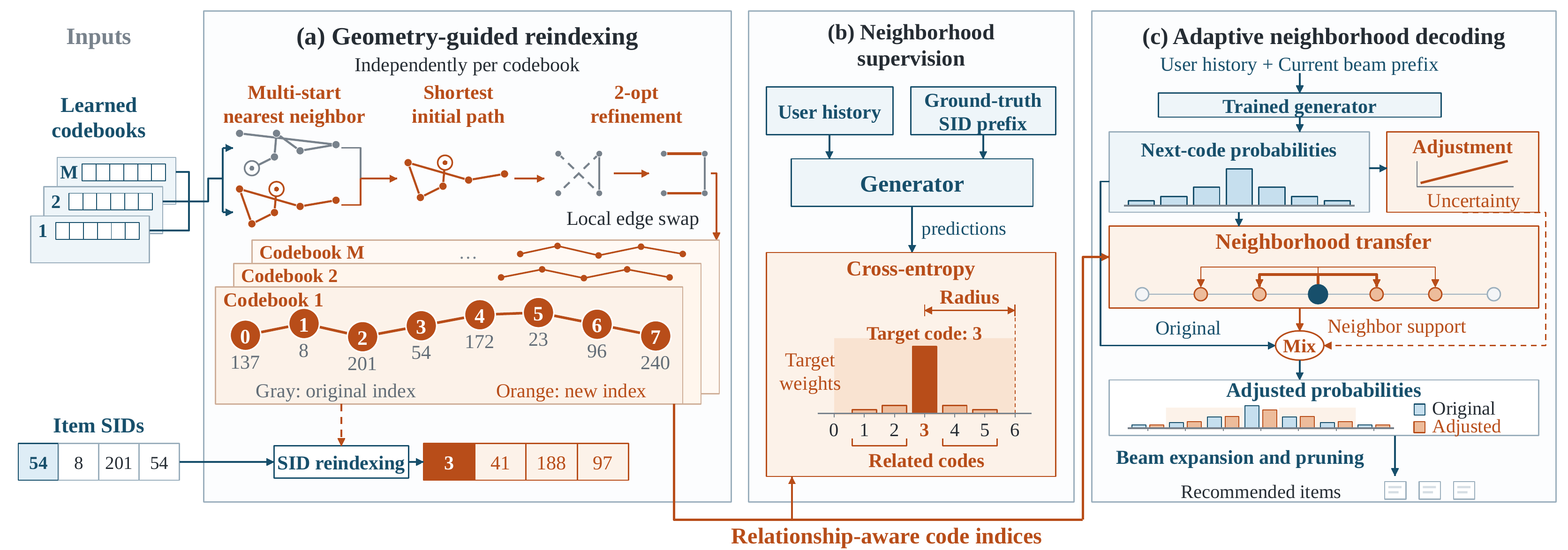}
    \caption{Overview of GenGR.
    (a) Geometry-guided reindexing constructs relationship-aware code indices.
    (b) Neighborhood supervision uses index-based neighborhoods to assign target weights to related codes.
    (c) Adaptive neighborhood decoding uses these indices to redistribute next-code probabilities according to prediction uncertainty.
    The adjusted probabilities are used to update the original next-code scores before beam expansion.
    Neighborhood transfer is illustrated for one code and applied to every code.}
    \Description{(a) GenGR selects the shortest of several nearest-neighbor paths in each codebook, refines it with 2-opt, and reindexes the codes along the path. The first code in the example SID changes from 54 to 3.
    (b) The target code 3 receives the largest weight, and nearby codes share the remaining weight.
    (c) Before beam expansion, GenGR mixes the original next-code probabilities with support from neighboring codes, restricted to valid continuations. Higher uncertainty increases the weight of this support.}
    \label{fig:method}
\end{figure*}

To support more generalizable recommendation through relationships among distinct SID codes, we propose GenGR.
Given learned codebooks and item SIDs, GenGR constructs relationship-aware code indices whose distances approximate local embedding proximity within each codebook.
Specifically, geometry-guided reindexing establishes these indices, which support neighborhood supervision during training and adaptive neighborhood decoding during inference.
Figure~\ref{fig:method} illustrates the framework.

\subsection{Codebook-Based Semantic Identifiers}
\label{sec:method_tokenizer}
In this work, we obtain the codebooks and item SIDs used by GenGR with a residual tokenizer that incorporates semantic and collaborative information, following prior item-tokenization work~\cite{rajput2023recommender,wang2024letter}.

For each item $i$, let $\mathbf{s}_i\in\mathbb{R}^{d_s}$ and $\mathbf{h}_i\in\mathbb{R}^{d_z}$ be its semantic and collaborative embeddings, where $d_s$ and $d_z$ are their respective dimensions.
An encoder $E_\phi:\mathbb{R}^{d_s}\rightarrow\mathbb{R}^{d_z}$ with parameters $\phi$ maps $\mathbf{s}_i$ to $\mathbf{z}_i=E_\phi(\mathbf{s}_i)$.
At each SID position $m\in\{1,\ldots,M\}$, the corresponding codebook contains $K$ code embeddings (also called codewords) $\mathbf{e}_{m,k}\in\mathbb{R}^{d_z}$ indexed by $k$.
The residual $\mathbf{r}_i^m$ represents item information not quantized at earlier levels, following residual vector quantization~\cite{lee2022autoregressive}.
Starting from $\mathbf{r}_i^1=\mathbf{z}_i$, we select the nearest code embedding and subtract it from the residual,
\begin{align}
    c_i^m &= \arg\min_{k\in\{0,\ldots,K-1\}}
    \left\|\mathbf{r}_i^m-\mathbf{e}_{m,k}\right\|_2^2, \\
    \mathbf{r}_i^{m+1} &= \mathbf{r}_i^m-\mathbf{e}_{m,c_i^m}.
\end{align}
The quantized item representation is $\bar{\mathbf{z}}_i=\sum_{m=1}^{M}\mathbf{e}_{m,c_i^m}$.

A decoder $D_\psi:\mathbb{R}^{d_z}\rightarrow\mathbb{R}^{d_s}$ with parameters $\psi$ reconstructs the semantic embedding from $\bar{\mathbf{z}}_i$.
The tokenizer objective combines semantic reconstruction, the residual-quantization loss $\mathcal{L}_{\mathrm{RQ}}$ for codebook fitting and encoder commitment, and the collaborative-alignment loss $\mathcal{L}_{\mathrm{CF}}$,
\begin{equation}
    \mathcal{L}_{\mathrm{tok}}
    =\|D_\psi(\bar{\mathbf{z}}_i)-\mathbf{s}_i\|_2^2
    +\omega\mathcal{L}_{\mathrm{RQ}}
    +\alpha_{\mathrm{CF}}\mathcal{L}_{\mathrm{CF}},
\end{equation}
Here, $\omega\geq0$ weights the quantization loss and $\alpha_{\mathrm{CF}}\geq0$ weights collaborative alignment.
The loss $\mathcal{L}_{\mathrm{CF}}$ applies in-batch cross-entropy to dot-product scores between $\bar{\mathbf{z}}_i$ and fixed collaborative embeddings, with the same item as the positive and other items as negatives.
The encoder takes semantic embeddings as input, while collaborative embeddings provide alignment supervision.
The learned code embeddings capture relationships among codes at the same SID position, which the next stage makes accessible through reindexing.

\subsection{Geometry-Guided Reindexing}
\label{sec:method_reindex}

Original code indices do not encode the relationships captured by the learned embeddings.
Within each fixed codebook, we therefore reorder codes so that local index distance serves as a proxy for embedding proximity.

Specifically, for codebook level $m$, let $\mathfrak{S}_K$ denote the set of permutations of the $K$ original code IDs.
For $\pi_m\in\mathfrak{S}_K$, new index $j\in\{0,\ldots,K-1\}$ refers to the original code embedding $\mathbf{e}_{m,\pi_m(j)}$.
To place similar embeddings at consecutive indices, we seek an ordering that minimizes the total Euclidean distance between consecutive embeddings,
\begin{equation}
    \pi_m^* = \arg\min_{\pi_m\in\mathfrak{S}_K}
    \sum_{j=0}^{K-2}
    \left\|\mathbf{e}_{m,\pi_m(j+1)}-
    \mathbf{e}_{m,\pi_m(j)}\right\|_2.
    \label{eq:reindex_objective}
\end{equation}
This objective arranges all code embeddings along a short path that visits each embedding once.
We approximate $\pi_m^*$ by constructing nearest-neighbor paths from multiple starting embeddings, selecting the shortest initial path, and then refining the selected path with 2-opt~\cite{croes1958method}.

After selecting $\pi_m$, we reorder the codebook rows and map each original code $c_i^m$ to its new index $\pi_m^{-1}(c_i^m)$, which we denote by $c_i^m$ hereafter.
This relabeling preserves each item's quantized representation by retaining its assigned code embeddings.
For two reindexed codes $a,b\in\{0,\ldots,K-1\}$ within the same codebook, we then define
\begin{equation}
    d_{\mathrm{rank}}(a,b)=|a-b|
\end{equation}
as a local proxy for embedding distance.
We apply the same mapping to history and target SIDs and keep the reindexed identifiers fixed during generator training and decoding.

After this one-time reindexing, local relationships can be accessed through scalar index differences, without repeatedly computing distances between code embeddings.
Neighborhoods can therefore be constructed from the reordered indices without retaining pairwise embedding similarities, providing a lightweight basis for both supervision and decoding.

\subsection{Neighborhood Supervision}
\label{sec:method_training}

Building on these indices, we introduce \emph{neighborhood supervision} to share each observed interaction's learning signal among related codes at the same SID position.
The target distribution assigns its greatest weight to the exact code and smaller weights to alternatives according to their proximity under $d_{\mathrm{rank}}$.
For a training pair with user history $\mathcal{H}_u$ and target item $i$, the generator predicts $p_\theta(v\mid\mathcal{H}_u,\mathbf{c}_i^{<m})$ at codebook level $m$, where $v\in\{0,\ldots,K-1\}$ is a candidate next code and $\mathbf{c}_i^{<m}$ is the target SID prefix.

For target code $c=c_i^m$, we first define a triangular neighborhood distribution whose weights decrease with index distance,
\begin{equation}
    q_r(v\mid c)=
    \frac{[r-|v-c|]_+}
    {\sum_{a=0}^{K-1}[r-|a-c|]_+},
    \qquad [x]_+=\max(x,0).
\end{equation}
The radius parameter $r>0$ controls the extent of supervision sharing by restricting the support to codes satisfying $|v-c|<r$.
This neighborhood can be selected directly from the target index $c$ and radius $r$, with the denominator normalizing the distribution at codebook boundaries.
We combine this neighborhood distribution with the exact-code target to obtain
\begin{equation}
    \tilde{q}_{\lambda,r}(v\mid c)
    =(1-\lambda)\mathbb{I}[v=c]+\lambda q_r(v\mid c),
    \label{eq:soft_target}
\end{equation}
where $\mathbb{I}[\cdot]$ is the indicator function and $\lambda\in[0,1]$ controls the contribution of the neighborhood distribution.
The generator learns from these neighborhood supervision targets by minimizing cross-entropy,
\begin{equation}
    \mathcal{L}_{\mathrm{gen}}
    =-\sum_{m=1}^{M}\sum_{v=0}^{K-1}
    \tilde{q}_{\lambda,r}(v\mid c_i^m)
    \log p_\theta(v\mid\mathcal{H}_u,\mathbf{c}_i^{<m}).
\end{equation}
Setting $\lambda=0$ or $r=1$ recovers the standard autoregressive objective in Equation~\ref{eq:autoregressive_loss}.

When $\lambda>0$ and $r>1$, non-target codes within radius $r$ receive positive target weights under the ground-truth SID prefix, extending each observed interaction's supervision to related code predictions within its decoding context.

\subsection{Adaptive Neighborhood Decoding}
\label{sec:method_diffusion}

During inference, beam search may discard plausible next-code alternatives before later SID positions can distinguish their continuations.
We therefore introduce \emph{adaptive neighborhood decoding}, which uses the same code indices as training to redistribute probability among related codes before beam expansion, allowing support from neighboring alternatives to influence which prefixes are retained.

At decoding step $m$, let $\mathcal{V}_m\subseteq\{0,\ldots,K-1\}$ contain the next codes that extend the current beam prefix toward an existing item's SID, as determined by a prefix tree (trie).
Given the original next-code log scores $s_m(v)$ after trie masking, we obtain the row vector $\mathbf{p}_m\in\mathbb{R}^{K}$ by normalizing $\exp(s_m(v))$ over $\mathcal{V}_m$ and setting $p_m(v)=0$ outside this set.

To distribute each code's probability among related alternatives, let $\mathcal{N}_k(a)$ contain the $k$ nearest distinct codes to $a$ within the current codebook under $d_{\mathrm{rank}}$, where $1\leq k\leq K-1$ is the neighborhood size.
We assign larger transfer weights to closer neighbors through a Gaussian kernel, with bandwidth $\sigma_a>0$ obtained by scaling the distance from $a$ to its $k$-th neighbor as specified in Appendix~\ref{sec:gengr_configuration}.
For code IDs $a$ and $b$, the resulting probability-transfer matrix $\mathbf{P}\in\mathbb{R}^{K\times K}$ is
\begin{equation}
    P_{ab}=
    \frac{\mathbb{I}[b\in\mathcal{N}_k(a)]
    \exp\!\left(-d_{\mathrm{rank}}(a,b)^2/(2\sigma_a^2)\right)}
    {\sum_{v\in\mathcal{N}_k(a)}
    \exp\!\left(-d_{\mathrm{rank}}(a,v)^2/(2\sigma_a^2)\right)}.
\end{equation}
Each row sums to one, and $P_{ab}$ specifies the fraction of code $a$'s probability transferred to neighboring code $b$.
Consequently, $\mathbf{p}_m\mathbf{P}$ aggregates the support each code receives from its neighbors, implementing probability diffusion over the reindexed codes.

When the generator is uncertain about the next code, neighborhood relationships provide an additional basis for comparing alternatives.
We therefore use normalized prediction entropy to increase the redistribution rate $\beta_m$ under uncertainty and reduce it for confident predictions,
\begin{align}
    H_m &= -\frac{\sum_{v\in\mathcal{V}_m}p_m(v)\log p_m(v)}
    {\log|\mathcal{V}_m|}, \\
    \beta_m &= \beta_{\max}H_m^{\gamma},
\end{align}
where $H_m\in[0,1]$ is normalized by the maximum entropy for the current valid set, $\beta_{\max}\in[0,1]$ bounds the redistribution rate, and $\gamma>0$ controls its dependence on uncertainty.
We use $0\log0=0$ and set $H_m=0$ when only one valid next code remains.
The adjusted distribution then combines the original prediction with neighborhood support,
\begin{equation}
    \tilde{\mathbf{p}}_m
    =(1-\beta_m)\mathbf{p}_m
    +\beta_m\operatorname{Renorm}_{\mathcal{V}_m}(\mathbf{p}_m\mathbf{P}).
    \label{eq:rank_diffusion}
\end{equation}
Here, $\operatorname{Renorm}_{\mathcal{V}_m}$ restricts the transferred probability to valid next codes and normalizes it to sum to one.
If none of these codes receives transferred probability, we keep the original distribution $\mathbf{p}_m$.

The adjusted probabilities are normalized separately within each beam prefix, while beam search compares continuations across prefixes.
Directly replacing the original scores with $\log\tilde{p}_m(v)$ would discard the original score mass assigned to valid continuations under each prefix.
We therefore update each valid code's score by its change in log probability,
\begin{equation}
    \tilde{s}_m(v)=s_m(v)+\log\tilde{p}_m(v)-\log p_m(v).
\end{equation}
This update preserves the sum of exponentiated scores over valid next codes for each prefix while adjusting their relative support according to the neighborhood relationships.
When $\beta_m=0$, the model uses its original next-code scores without neighborhood adjustment.

Together, these components use the same code indices to share supervision and redistribute probability among related codes at the same SID position, providing a basis for more generalizable recommendation.

\Needspace{18\baselineskip}
\section{Experiments}
\label{sec:experiments}

Our experiments address the following research questions:
\begin{itemize}[leftmargin=*]
    \item \textbf{RQ1:} How does GenGR compare with existing recommendation methods?
    \item \textbf{RQ2:} How do different components and hyperparameter settings affect GenGR's performance?
    \item \textbf{RQ3:} How well does GenGR predict unseen item-to-item transitions between items observed during training?
    \item \textbf{RQ4:} How does GenGR use code relationships during training and decoding?
\end{itemize}

\subsection{Experimental Setup}
\label{sec:experimental_setup}

\noindent\textbf{Datasets.}
Following prior recommendation studies~\cite{hou2024bridging,wang2024letter,ni2023content}, we evaluate GenGR on three widely used public benchmarks covering product and short-video recommendation.
(1) \textit{Games} contains reviews of video-game products from Amazon Reviews'23~\cite{hou2024bridging}.\footnote{\label{fn:amazon_reviews}\url{https://amazon-reviews-2023.github.io/}}
(2) \textit{MicroLens-50K} records user--video interactions from a short-video platform~\cite{ni2023content}.\footnote{\url{https://github.com/westlake-repl/MicroLens}}
(3) \textit{Instrument} contains reviews of musical-instrument products from Amazon Reviews'23~\cite{hou2024bridging}.\textsuperscript{\ref{fn:amazon_reviews}}
We construct item semantic embeddings from product and video titles.
For each dataset, we apply iterative five-core filtering and split interactions globally by time into training, validation, and test sets at an 8:1:1 ratio.
Table~\ref{tab:dataset_statistics} summarizes the processed dataset statistics.

\begin{table}[t]
    \centering
    \footnotesize
    \setlength{\tabcolsep}{2pt}
    \renewcommand{\arraystretch}{1.05}
    \caption{Statistics of the three datasets across all processed splits.
    \#Inter./\#user denotes the average number of interactions per user.
    Density is the fraction of observed user--item pairs.}
    \label{tab:dataset_statistics}
    \begin{tabular*}{\columnwidth}{@{\extracolsep{\fill}}lrrrrr@{}}
        \toprule
        Dataset & \#User & \#Item & \#Interaction & \#Inter./\#user & Density \\
        \midrule
        \textbf{Games} & 86,150 & 20,488 & 707,081 & 8.21 & 4.01e-04 \\
        \textbf{MicroLens-50K} & 45,886 & 12,413 & 288,274 & 6.28 & 5.06e-04 \\
        \textbf{Instrument} & 53,598 & 22,391 & 469,305 & 8.76 & 3.91e-04 \\
        \bottomrule
    \end{tabular*}
\end{table}

\begin{table*}[t]
    \centering
    \small
    \setlength{\tabcolsep}{2.2pt}
    \renewcommand{\arraystretch}{1.08}
    \caption{User-macro performance under the full-ranking evaluation protocol.
    H and N denote Hit Rate and NDCG, respectively.
    The best and second-best values for each metric are bold and underlined.
    A superscript * indicates that the best result is significantly better than the second-best result under a $t$-test with $p<0.01$.}
    \label{tab:main_results}
    \begin{tabular}{l*{12}{r}}
        \toprule
        \multirow{2}{*}{\textbf{Model}} & \multicolumn{4}{c}{\textbf{Games}} & \multicolumn{4}{c}{\textbf{MicroLens-50K}} & \multicolumn{4}{c}{\textbf{Instrument}} \\
        \cmidrule(lr){2-5} \cmidrule(lr){6-9} \cmidrule(lr){10-13}
        & \textbf{H@5} & \textbf{H@10} & \textbf{N@5} & \textbf{N@10} & \textbf{H@5} & \textbf{H@10} & \textbf{N@5} & \textbf{N@10} & \textbf{H@5} & \textbf{H@10} & \textbf{N@5} & \textbf{N@10} \\
        \midrule
        \multicolumn{13}{l}{\textit{Traditional Recommenders}} \\
        \textbf{SASRec} & 0.00790 & 0.01810 & 0.00569 & 0.00895 & 0.00998 & 0.01748 & 0.00609 & 0.00855 & 0.01151 & 0.01722 & 0.00735 & 0.00925 \\
        \textbf{BERT4Rec} & 0.00634 & 0.01123 & 0.00404 & 0.00572 & \underline{0.01623} & 0.02524 & \underline{0.01016} & \underline{0.01307} & 0.00830 & 0.01392 & 0.00544 & 0.00729 \\
        \textbf{GRU4Rec} & 0.00352 & 0.00422 & 0.00269 & 0.00291 & 0.00328 & 0.00576 & 0.00188 & 0.00270 & 0.01147 & 0.01724 & 0.00732 & 0.00919 \\
        \textbf{LightGCN} & 0.00679 & 0.01750 & 0.00381 & 0.00706 & 0.00851 & 0.01464 & 0.00499 & 0.00695 & 0.01174 & 0.01607 & 0.00740 & 0.00875 \\
        \midrule
        \multicolumn{13}{l}{\textit{Generative Recommenders}} \\
        \textbf{HSTU} & 0.01304 & 0.02445 & 0.00779 & 0.01145 & 0.01503 & \underline{0.02692} & 0.00827 & 0.01209 & 0.01064 & 0.01567 & 0.00694 & 0.00852 \\
        \textbf{TIGER} & 0.01162 & 0.01826 & 0.00746 & 0.00964 & 0.00483 & 0.00820 & 0.00311 & 0.00418 & 0.01212 & 0.01719 & 0.00758 & 0.00923 \\
        \textbf{LETTER} & 0.01470 & 0.02632 & 0.00941 & 0.01314 & 0.01485 & 0.02582 & 0.00866 & 0.01218 & \underline{0.01379} & \underline{0.02216} & 0.00849 & 0.01120 \\
        \textbf{RPG} & 0.00825 & 0.01090 & 0.00456 & 0.00540 & 0.00063 & 0.00114 & 0.00051 & 0.00068 & 0.00724 & 0.01102 & 0.00504 & 0.00625 \\
        \textbf{ActionPiece} & 0.00551 & 0.01630 & 0.00311 & 0.00661 & 0.00035 & 0.00084 & 0.00018 & 0.00034 & 0.01160 & 0.01727 & 0.00738 & 0.00924 \\
        \textbf{EAGER} & \underline{0.01603} & \underline{0.02695} & \underline{0.01022} & \underline{0.01373} & 0.01467 & 0.02634 & 0.00905 & 0.01275 & 0.01284 & 0.02061 & 0.00846 & 0.01096 \\
        \textbf{ETEGRec} & 0.01092 & 0.01484 & 0.00729 & 0.00854 & 0.00386 & 0.00722 & 0.00268 & 0.00376 & 0.00421 & 0.00734 & 0.00255 & 0.00356 \\
        \textbf{ReSID} & 0.01352 & 0.02392 & 0.00898 & 0.01237 & 0.01180 & 0.02097 & 0.00763 & 0.01058 & 0.01373 & 0.02168 & \underline{0.00909} & \underline{0.01160} \\
        \textbf{TopoGR} & 0.01281 & 0.01881 & 0.00840 & 0.01035 & 0.01266 & 0.02006 & 0.00765 & 0.01002 & 0.01313 & 0.02008 & 0.00893 & 0.01116 \\
        \addlinespace[2pt]
        \textbf{GenGR (ours)} & \textbf{0.01700}$^{*}$ & \textbf{0.02985}$^{*}$ & \textbf{0.01125}$^{*}$ & \textbf{0.01537}$^{*}$ & \textbf{0.01927}$^{*}$ & \textbf{0.03017}$^{*}$ & \textbf{0.01235}$^{*}$ & \textbf{0.01580}$^{*}$ & \textbf{0.01545}$^{*}$ & \textbf{0.02628}$^{*}$ & \textbf{0.00975}$^{*}$ & \textbf{0.01323}$^{*}$ \\
        \bottomrule
    \end{tabular}
\end{table*}

\noindent\textbf{Evaluation protocol and metrics.}
All methods use the same training, validation, and test splits.
We adopt rolling evaluation, predicting each test target from the user's available preceding interactions and retaining at most 20 recent items in the history.
Evaluation uses the full item set without sampled negatives, avoiding the ranking inconsistencies associated with sampled metrics~\cite{krichene2020sampled}.
GenGR retrieves candidates through trie-constrained beam search without exhaustively scoring every item.

Following the top-$K$ evaluation used in TIGER~\cite{rajput2023recommender} and LETTER~\cite{wang2024letter}, we assess ranking performance at cutoffs 5 and 10 using Hit Rate and normalized discounted cumulative gain (NDCG)~\cite{jarvelin2002cumulated}.
Hit Rate measures whether the target appears within the cutoff and equals Recall when each instance has one target, while NDCG also accounts for the target's rank.
Because users contribute different numbers of test instances, we first average each metric within a user and then average across users.

\noindent\textbf{Baselines.}
We compare GenGR with thirteen traditional and generative recommenders covering sequence modeling, collaborative graph learning, and different approaches to item tokenization and generation.

\begingroup\emergencystretch=2em
\textit{Traditional recommenders:}
\textbf{SASRec}~\cite{kang2018self}, \textbf{BERT4Rec}~\cite{sun2019bert4rec}, \textbf{GRU4Rec}~\cite{hidasi2015session}, and \textbf{LightGCN}~\cite{he2020lightgcn}.

\textit{Generative recommenders:}
\textbf{HSTU}~\cite{zhai2024actions}, \textbf{TIGER}~\cite{rajput2023recommender}, \textbf{LETTER}~\cite{wang2024letter}, \textbf{RPG}~\cite{hou2025rpg}, \textbf{ActionPiece}~\cite{hou2025actionpiece}, \textbf{EAGER}~\cite{wang2024eager}, \textbf{ETEGRec}~\cite{liu2024end}, \textbf{ReSID}~\cite{liang2026rethinking}, and \textbf{TopoGR}~\cite{zheng2026topogr}.
Detailed baseline descriptions are provided in Appendix~\ref{sec:baseline_details}.
\par\endgroup

\noindent\textbf{Implementation details.}
All experiments are conducted on machines equipped with NVIDIA L20 GPUs.
GenGR's generator uses a learning rate of $5\times10^{-5}$, at most 50 training epochs, and checkpoint selection by minimum validation loss with patience 3.
GenGR uses Flan-T5-base~\cite{raffel2020exploring,chung2024scaling} as the backbone model, a global batch size of 512, four residual code levels with 256 codes per level, and 32-dimensional codewords.
Autoregressive SID methods use 20 beams.
We use official baseline implementations when available and otherwise faithfully reimplement the methods from their papers.
Baseline hyperparameters are tuned over the search ranges specified in the official repositories or original papers.
GenGR's hyperparameter search ranges, selected configurations, and additional implementation details are provided in Appendix~\ref{sec:gengr_configuration}.

\subsection{Main Results (RQ1)}
\label{sec:main_results}
To assess the overall effectiveness of GenGR, we compare it with traditional and generative recommenders under the same full-ranking evaluation protocol.
Table~\ref{tab:main_results} reports the results, from which we draw two observations.

\begingroup\emergencystretch=1em
(1) GenGR achieves consistently strong ranking performance.
GenGR ranks first in all 12 dataset--metric comparisons, achieving the highest Hit Rate and NDCG at both cutoffs on all three datasets.
(2) GenGR's advantage holds across datasets with different strongest baselines.
EAGER achieves the strongest baseline NDCG@10 on Games, BERT4Rec on MicroLens-50K, and ReSID on Instrument.
On MicroLens-50K, BERT4Rec outperforms all evaluated generative baselines in NDCG@10, while HSTU leads the baselines in Hit@10.
GenGR's gains therefore span datasets favoring different recommendation approaches.
\par\endgroup

\subsection{Component and Hyperparameter Analysis~(RQ2)}
\label{sec:component_hyperparameter_analysis}

\subsubsection{Ablation Study}
\label{sec:ablation}

\begin{figure}[t]
    \centering
    \includegraphics[width=\columnwidth,trim=0 12bp 0 0,clip]{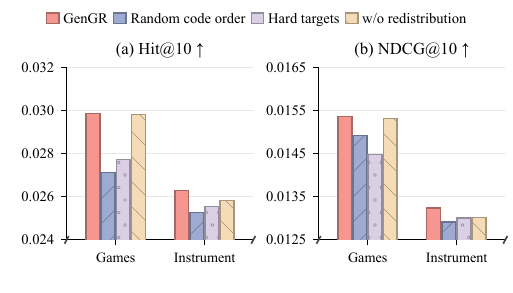}
    \captionsetup{skip=4pt}
    \caption{Hit@10 and NDCG@10 for GenGR and its component ablations on Games and Instrument.
    Controls use random code order, hard supervision targets, or decoding without probability redistribution, with the remaining main-table settings unchanged.}
    \Description{Two bar charts compare GenGR and three component controls at the main-table settings on Games and Instrument.
    Coral, blue, purple, and yellow bars distinguish the four conditions, with additional hatch patterns for the controls and explicitly marked nonzero baselines.}
    \label{fig:ablation}
\end{figure}

\begingroup\emergencystretch=1em
To assess the contribution of each component, we conduct ablation experiments.
We replace geometry-guided reindexing with random code order, replace neighborhood supervision with hard targets, or disable probability redistribution in adaptive neighborhood decoding.
Each variant retains the remaining main-table settings.
Figure~\ref{fig:ablation} reports Hit@10 and NDCG@10, yielding three observations.
\par\endgroup

(1) Geometry-guided reindexing yields index neighborhoods that improve ranking performance over random code ordering.
Random code order reduces both metrics on both datasets, producing the largest Hit@10 decrease on Games and the largest decreases in both metrics on Instrument.
(2) Neighborhood supervision improves ranking performance over hard targets.
Using hard targets lowers both metrics on both datasets and produces the largest NDCG@10 decrease on Games.
(3) Adaptive neighborhood decoding provides additional gains.
Disabling probability redistribution lowers both metrics, with smaller decreases on Games and more pronounced decreases on Instrument.
These ablations indicate that each component contributes to the performance of the full framework.

\subsubsection{Hyperparameter Analysis}
\label{sec:hyperparameter_analysis}

\begin{figure}[t]
    \centering
    \includegraphics[width=\columnwidth]{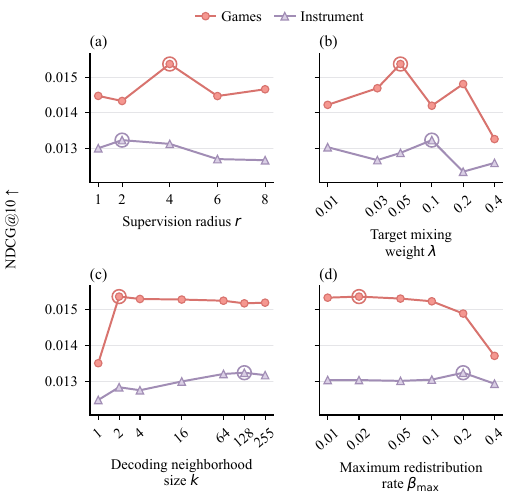}
    \captionsetup{skip=4pt}
    \caption{NDCG@10 sensitivity to (a) supervision radius $r$, (b) target mixing weight $\lambda$, (c) decoding neighborhood size $k$, and (d) maximum redistribution rate $\beta_{\max}$ on Games and Instrument.
    Open circles mark the main-table settings, which also attain the highest observed value on each curve.}
    \Description{Four line plots in a two-by-two grid show user-macro NDCG@10 on Games and Instrument, with one shared legend and y scale.
    The top row varies supervision radius and target mixing weight, while the bottom row varies decoding neighborhood size and maximum redistribution rate.
    Each curve varies one parameter from the corresponding main-table configuration.
    The radius axis is linear, while the other parameter axes are logarithmic.
    Open circles mark the main-table settings and the curve maxima.
    All 48 observations are connected without smoothing.}
    \label{fig:sensitivity}
\end{figure}

To examine how neighborhood extent and the strength of information sharing affect performance, we vary the supervision radius $r$, target mixing weight $\lambda$, decoding neighborhood size $k$, and maximum redistribution rate $\beta_{\max}$.
Starting from the main-table configurations, we vary one parameter at a time while keeping the others fixed.
Figure~\ref{fig:sensitivity} reports NDCG@10 on Games and Instrument, with training parameters in (a,b) and decoding parameters in (c,d).
The search ranges and main-table configurations are provided in Appendix~\ref{sec:gengr_configuration}.

Detailed analysis of these trends is provided in Appendix~\ref{sec:hyperparameter_trends}.

\subsection{Generalization to Unseen Transitions (RQ3)}
\label{sec:rq4_generalization}

To assess generalization beyond observed item pairs, we evaluate recommendations on unseen item-to-item transitions.
For an evaluation instance $(\mathcal{H}_u,i_{T+1})$, the transition is unseen when both the last history item $i_T$ and the target item $i_{T+1}$ occur in training, but their ordered pair $(i_T,i_{T+1})$ never occurs as adjacent items in any training sequence.
This setting tests whether information learned from observed items and interactions supports recommendation for previously unobserved ordered item pairs.
This condition determines the evaluation subset, while predictions use the available interaction history $\mathcal{H}_u$.
We compare GenGR with six representative generative recommenders: HSTU, TIGER, LETTER, ActionPiece, ReSID, and TopoGR.
These baselines cover different sequence models, tokenization strategies, and uses of identifier structure.
All methods use the same evaluation instances, available histories, and full-ranking evaluation protocol.

\begin{table}[t]
    \centering
    \small
    \setlength{\tabcolsep}{4pt}
    \caption{NDCG@10 on unseen transitions between items observed during training.
    All methods use the same dataset-specific configurations as in the main results.}
    \label{tab:rq3_unseen_transitions}
    \begin{tabular}{lccc}
        \toprule
        \textbf{Method} & \textbf{Games} & \textbf{MicroLens-50K} & \textbf{Instrument} \\
        \midrule
        \textbf{HSTU} & 0.00685 & 0.00744 & 0.00680 \\
        \textbf{LETTER} & 0.00867 & 0.00868 & 0.00904 \\
        \textbf{TIGER} & 0.00693 & 0.00298 & 0.00740 \\
        \textbf{ActionPiece} & 0.00544 & 0.00019 & 0.00737 \\
        \textbf{ReSID} & 0.00808 & 0.00703 & 0.00913 \\
        \textbf{TopoGR} & 0.00638 & 0.00601 & 0.00821 \\
        \addlinespace[2pt]
        \textbf{GenGR} & \textbf{0.01010} & \textbf{0.01095} & \textbf{0.01029} \\
        \bottomrule
    \end{tabular}
\end{table}

Table~\ref{tab:rq3_unseen_transitions} reports results on the unseen-transition subset.
GenGR outperforms all six baselines in NDCG@10 across the three datasets.
LETTER is the strongest baseline on Games and MicroLens-50K, while ReSID leads on Instrument.
These results show that GenGR's ranking advantage extends to previously unobserved ordered item pairs and holds across the compared tokenization and identifier-structure designs.

\begin{figure}[!htb]
    \centering
    \includegraphics[width=\columnwidth]{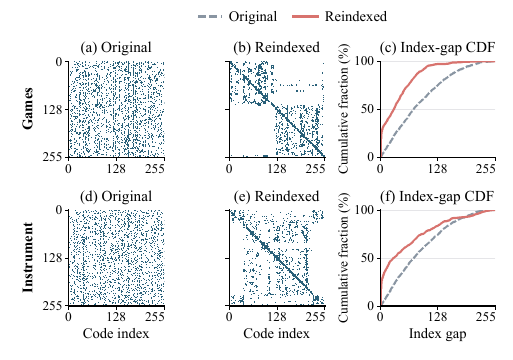}
    \captionsetup{skip=4pt}
    \caption{Code-neighbor relations before and after reindexing on Games (top) and Instrument (bottom).
    Marked entries link each row code to its eight nearest embedding neighbors in the first codebook, shown under (a,d) original and (b,e) reindexed indices.
    Embeddings and neighbor pairs remain fixed.
    (c,f) show cumulative distributions of the absolute index gaps between these neighbor pairs.}
    \Description{Six panels compare fixed embedding-neighbor relations under original and reindexed code indices on Games and Instrument.
    Reindexing concentrates more relations near the matrix diagonal.
    The cumulative distributions show median index gaps decreasing from 74 to 30 on Games and from 75 to 30 on Instrument.}
    \label{fig:reindex_locality}
\end{figure}

\Needspace{8\baselineskip}
\subsection{In-depth Analysis (RQ4)}
\label{sec:in_depth_analysis}

Building on the component ablations, we examine how reindexing localizes related codes, how neighbor selection affects supervision, and how neighborhood support and prediction uncertainty affect decoding.
We further assess the computational cost of using these relationships in Section~\ref{sec:efficiency_analysis}.

\subsubsection{Effect of Geometry-Guided Reindexing}
\label{sec:reindex_visualization}

To assess whether geometry-guided reindexing improves the index-space locality of embedding neighbors, we analyze the first-level codebooks.
For each code, we identify its eight nearest neighbors by Euclidean distance in the learned embedding space and compare their absolute index gaps before and after reindexing, keeping the embeddings and neighbor pairs fixed.
Figure~\ref{fig:reindex_locality} shows that the neighbor relations scattered under the original indices in (a,d) become more concentrated near the diagonal after reindexing in (b,e).
The cumulative distributions in (c,f) further show that the median index gap decreases from 74 to 30 on Games and from 75 to 30 on Instrument.
These results indicate that reindexing makes embedding neighborhoods more localized in index space.

\subsubsection{Effect of Neighborhood Supervision}
\label{sec:supervision}

To assess whether supervision benefits from code relationships rather than target smoothing alone, we compare four target distributions.
All variants use the main-table training settings with identical input SIDs, initialization, and data.
Hard uses one-hot targets, while GenGR (supervision) uses the neighborhood supervision targets in Equation~\ref{eq:soft_target}.
Uniform distributes GenGR's non-target probability mass uniformly across the other codes at the same SID position, matching this mass for each target.
Random permutes the non-target code assignments while preserving the exact-code target weight, neighbor count, and neighbor weights.
Each variant selects its checkpoint by its own validation objective following the main training procedure.
We use ordinary beam search with width 20 and disable probability redistribution to isolate the effect of supervision.

\begin{figure}[t]
    \centering
    \includegraphics[width=\columnwidth]{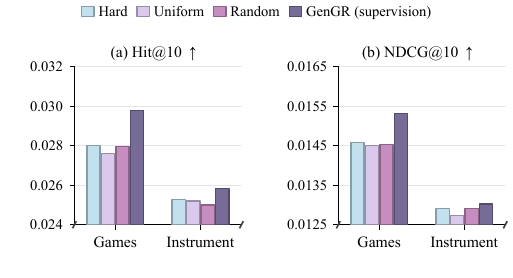}
    \captionsetup{skip=4pt}
    \caption{Hit@10 and NDCG@10 for four supervision targets on Games and Instrument.
    GenGR (supervision) uses neighborhood supervision targets.
    All variants use ordinary beam search with width 20 and probability redistribution disabled.}
    \Description{Grouped bars compare user-macro Hit at ten and NDCG at ten over all test instances for Hard, Uniform, Random, and GenGR (supervision) on Games and Instrument.
    GenGR (supervision) achieves the highest value in each dataset-metric comparison.
    Diagonal axis-break marks indicate nonzero lower limits.}
    \label{fig:supervision}
\end{figure}

\begingroup
\emergencystretch=1em
Figure~\ref{fig:supervision} reports user-macro Hit@10 and NDCG@10 over all test instances, yielding two observations.
(1) Neighborhood supervision outperforms uniform smoothing.
GenGR (supervision) achieves the highest values on both metrics and datasets, improving NDCG@10 over Uniform by 5.58\% on Games and 2.27\% on Instrument.
Uniform remains slightly below Hard on both metrics, suggesting that spreading supervision uniformly does not provide the same benefit as using related codes.
(2) The choice of supervised neighbors matters beyond their weights.
GenGR (supervision) improves NDCG@10 over Random by 5.40\% on Games and 0.82\% on Instrument.
With non-target probability mass or neighbor weights controlled, these results favor sharing supervision with related codes.
\par\endgroup

\subsubsection{Effect of Adaptive Neighborhood Decoding}
\label{sec:decoding_analysis}

To examine how code relationships and prediction uncertainty affect decoding, we compare five strategies.
All strategies use the same main-table checkpoint and input SIDs within each dataset, with beam width fixed at 20.
We retain the main-table neighborhood size $k$ and maximum redistribution rate $\beta_{\max}$.
Ordinary uses trie-constrained beam search without probability redistribution, while GenGR (decoding) applies adaptive neighborhood decoding before beam expansion.

To examine the redistribution rate, Fixed uses $\beta_{\max}$ at every eligible state.
Depth-fixed replaces the entropy-dependent rate with its mean at each SID position over eligible states in GenGR's validation decoding trajectories.
This allows redistribution strength to vary across SID positions while removing its dependence on the current prediction's uncertainty.
The comparison with Depth-fixed therefore tests whether adapting to individual prediction states provides benefits beyond using position-specific fixed rates.

To examine neighbor selection, Random-adaptive retains the entropy-dependent rate but randomly reassigns neighbor identities, preserving each code's neighbor count and transfer weights.
We report its mean performance over five random neighbor assignments.

\begin{table}[t]
    \centering
    \small
    \setlength{\tabcolsep}{3pt}
    \caption{Decoding comparisons with a fixed GenGR checkpoint within each dataset and beam width of 20.
    GenGR (decoding) denotes adaptive neighborhood decoding.
    Random-adaptive reports mean performance over five random neighbor assignments.
    Best values are bold.}
    \label{tab:decoding_controls}
    \begin{tabular*}{\columnwidth}{@{\extracolsep{\fill}}lrrrr@{}}
        \toprule
        \multirow{2}{*}{\textbf{Decoding strategy}} & \multicolumn{2}{c}{\textbf{Games}} & \multicolumn{2}{c}{\textbf{Instrument}} \\
        \cmidrule(lr){2-3} \cmidrule(lr){4-5}
        & \textbf{Hit@10}$\uparrow$ & \textbf{NDCG@10}$\uparrow$ & \textbf{Hit@10}$\uparrow$ & \textbf{NDCG@10}$\uparrow$ \\
        \midrule
        \textbf{Ordinary} & 0.02980 & 0.01531 & 0.02583 & 0.01302 \\
        \textbf{Depth-fixed} & 0.02978 & 0.01536 & 0.02612 & 0.01309 \\
        \textbf{Fixed} & 0.02948 & 0.01529 & 0.02563 & 0.01295 \\
        \textbf{Random-adaptive} & 0.02971 & 0.01529 & 0.02609 & 0.01322 \\
        \textbf{GenGR (decoding)} & \textbf{0.02985} & \textbf{0.01537} & \textbf{0.02628} & \textbf{0.01323} \\
        \bottomrule
    \end{tabular*}
\end{table}

Table~\ref{tab:decoding_controls} reports user-macro Hit@10 and NDCG@10 over all test instances, yielding two observations.
(1) Incorporating neighborhood support improves ranking performance.
GenGR (decoding) achieves the highest Hit@10 and NDCG@10 on both datasets, outperforming Ordinary without increasing the beam width.
It also exceeds Random-adaptive on both metrics.
These comparisons favor using the reindexed code relationships to combine predictive support before beam expansion.
(2) Adaptive redistribution performs favorably against fixed-rate alternatives.
GenGR (decoding) outperforms Fixed and Depth-fixed on both metrics.
Fixed falls below Ordinary on both datasets, suggesting that applying the maximum redistribution rate uniformly can weaken ranking performance.
The advantage over Depth-fixed further supports adjusting redistribution strength to the current prediction's uncertainty beyond using position-specific fixed rates.

\subsubsection{Efficiency Analysis}
\label{sec:efficiency_analysis}

We assess the computational cost of using code relationships on Games and Instrument.
Reindexing all four codebooks takes less than 0.85 seconds on CPU and is performed once before generator training.
Neighborhood supervision changes training time by less than 1\% relative to hard-target training.

\begingroup\emergencystretch=1em
For decoding, we assess the ranking--time trade-off with GenGR checkpoints fixed within each dataset.
We average generation time per instance within each run and report the median across three runs.
Table~\ref{tab:efficiency} shows that GenGR with a beam width of 20 achieves higher NDCG@10 than ordinary beam search with beam widths of 20, 40, and 80, while taking approximately the same generation time as ordinary beam search with a beam width of 20.
Its generation time is approximately half that of ordinary beam search with a beam width of 40 and one quarter that with a beam width of 80.
\par\endgroup

\begin{table}[ht]
    \centering
    \small
    \setlength{\tabcolsep}{3pt}
    \renewcommand{\arraystretch}{1.05}
    \caption{Ranking performance and generation time for ordinary beam search (Beam) and GenGR with adaptive neighborhood decoding.
    Numbers in parentheses indicate beam widths.
    N@10 denotes full-test user-macro NDCG@10, and time is in ms/instance.
    Best values are bold.}
    \label{tab:efficiency}
    \begin{tabular*}{\columnwidth}{@{\extracolsep{\fill}}lrrrr@{}}
        \toprule
        \multirow{2}{*}{Decoding} & \multicolumn{2}{c}{Games} & \multicolumn{2}{c}{Instrument} \\
        \cmidrule(lr){2-3} \cmidrule(lr){4-5}
        & N@10$\uparrow$ & Time$\downarrow$ & N@10$\uparrow$ & Time$\downarrow$ \\
        \midrule
        Beam (20) & 0.015311 & 21.04 & 0.013021 & 21.23 \\
        Beam (40) & 0.015235 & 40.64 & 0.013031 & 40.87 \\
        Beam (80) & 0.015235 & 79.53 & 0.013028 & 78.86 \\
        GenGR (beam 20) & \textbf{0.015365} & \textbf{20.21} & \textbf{0.013234} & \textbf{20.56} \\
        \bottomrule
    \end{tabular*}
\end{table}

\section{Conclusion}
\label{sec:conclusion}

In this paper, we propose GenGR, which constructs relationship-aware code indices to support neighborhood supervision and adaptive neighborhood decoding.
Experiments on three public benchmarks demonstrate improved ranking performance, including consistent gains over the evaluated generative baselines on unseen transitions between items observed during training.
Ablation studies and controlled comparisons support the use of related-code neighborhoods in supervision and decoding, as well as uncertainty-dependent adjustment of the redistribution strength.
Together, these findings suggest that using relationship-aware code indices in both training and inference offers a lightweight approach to improving generalization in generative recommendation.

\clearpage

\bibliographystyle{ACM-Reference-Format}
\bibliography{bibfile}

\clearpage

\appendix
\section{Implementation Details}
\label{sec:implementation_details}

\subsection{Baseline Descriptions}
\label{sec:baseline_details}
This subsection supplements the baseline comparison in Section~\ref{sec:experimental_setup} with descriptions of the traditional and generative recommenders.

\noindent\textbf{Traditional recommenders.}
(1) \textbf{SASRec}~\cite{kang2018self} uses causal self-at\-ten\-tion to capture dependencies in a user's interaction history and predict the next item.
(2) \textbf{BERT4Rec}~\cite{sun2019bert4rec} learns bidirectional sequence representations through masked-item prediction, using context on both sides of masked positions during training.
(3) \textbf{GRU4Rec}~\cite{hidasi2015session} uses gated recurrent units to update a sequential representation of user behavior for next-item prediction.
(4) \textbf{LightGCN}~\cite{he2020lightgcn} propagates user and item embeddings over the interaction graph and combines representations from multiple layers to capture collaborative relationships.

\noindent\textbf{Generative recommenders.}
(5) \textbf{HSTU}~\cite{zhai2024actions} formulates recommendation as next-action generation and uses a sequential-transduction architecture to model large-scale action histories.
(6) \textbf{TIGER}~\cite{rajput2023recommender} quantizes item content into semantic identifiers and autoregressively generates the next item's identifier conditioned on the user's history.
(7) \textbf{LETTER}~\cite{wang2024letter} incorporates semantic alignment, collaborative signals, and code diversity into item tokenization, together with a ranking-guided generation objective.
(8) \textbf{RPG}~\cite{hou2025rpg} predicts long semantic identifiers in parallel and searches a graph connecting similar identifiers during decoding.
(9) \textbf{ActionPiece}~\cite{hou2025actionpiece} constructs context-dependent tokens by merging item-feature patterns within and across actions, then models the resulting token sequences for recommendation.
(10) \textbf{EAGER}~\cite{wang2024eager} uses a shared encoder and two autoregressive decoders to generate behavioral and semantic codes, then fuses their beam candidates by confidence.
(11) \textbf{ETEGRec}~\cite{liu2024end} alternates tokenizer and recommender optimization with discrete and continuous alignment losses to learn recommendation-oriented identifiers end to end.
(12) \textbf{ReSID}~\cite{liang2026rethinking} uses field-aware masked auto-encoding to learn item representations from structured features and globally aligned orthogonal quantization to construct compact, predictable semantic identifiers.
(13) \textbf{TopoGR}~\cite{zheng2026topogr} learns binary semantic identifiers and incorporates their Hamming geometry into input representations, soft training targets, and candidate reranking.

\subsection{GenGR Configuration}
\label{sec:gengr_configuration}
This subsection supplements the description of GenGR in Section~\ref{sec:method} and the experimental setup in Section~\ref{sec:experimental_setup} with additional implementation settings.
We use a collaborative-alignment weight of $\alpha_{\mathrm{CF}}=0.003$.
For each codebook, we sample 32 distinct starting codes and construct a nearest-neighbor path from each start.
We select the shortest initial path and apply up to three 2-opt passes, stopping early if a pass yields no improvement.
In the supervision comparison in Section~\ref{sec:supervision}, the end-of-sequence (EOS) token retains hard supervision for all variants.

For GenGR, we vary the supervision radius over $r\in\{1,\allowbreak 2,\allowbreak 4,\allowbreak 6,\allowbreak 8\}$ and the target mixing weight over $\lambda\in\{0.01,\allowbreak 0.03,\allowbreak 0.05,\allowbreak 0.1,\allowbreak 0.2,\allowbreak 0.4\}$.
For decoding, we vary the neighborhood size over $k\in\{1,\allowbreak 2,\allowbreak 4,\allowbreak 16,\allowbreak 64,\allowbreak 128,\allowbreak 255\}$ and the maximum redistribution rate over $\beta_{\max}\in\{0.01,\allowbreak 0.02,\allowbreak 0.05,\allowbreak 0.1,\allowbreak 0.2,\allowbreak 0.4\}$.
All configurations use entropy exponent $\gamma=1$, which makes the redistribution rate linear in normalized entropy, and a bandwidth scale of 1, so each row bandwidth equals its $k$-th-neighbor distance under $d_{\mathrm{rank}}$.
Table~\ref{tab:gengr_hyperparameters} reports the selected supervision radius $r$, target mixing weight $\lambda$, decoding neighborhood size $k$, and maximum redistribution rate $\beta_{\max}$ for each dataset.

\begin{table}[ht]
    \centering
    \caption{Main-table configurations.}
    \label{tab:gengr_hyperparameters}
    \begin{tabular}{lrrrr}
        \toprule
        \textbf{Dataset} & $\boldsymbol{r}$ & $\boldsymbol{\lambda}$ & $\boldsymbol{k}$ & $\boldsymbol{\beta}_{\max}$ \\
        \midrule
        Games & 4 & 0.05 & 2 & 0.02 \\
        MicroLens-50K & 2 & 0.03 & 16 & 0.02 \\
        Instrument & 2 & 0.1 & 128 & 0.2 \\
        \bottomrule
    \end{tabular}
\end{table}

\section{Additional Experimental Analysis}
\label{sec:additional_experimental_analysis}

\subsection{Hyperparameter Trends}
\label{sec:hyperparameter_trends}

This subsection provides the detailed interpretation of the hyperparameter curves in Figure~\ref{fig:sensitivity}, complementing Section~\ref{sec:hyperparameter_analysis}.

(1) Neighborhood supervision benefits from a balance between exact-code learning and local supervision sharing.
The curves in (a,b) favor intermediate radii and target mixing weights, while larger values remain below the peaks on both datasets.
These results suggest that extending target mass too broadly or placing too much weight on neighborhood supervision can weaken its benefit.
(2) Adaptive neighborhood decoding favors different neighborhood sizes and redistribution strengths across datasets.
Games achieves its highest observed NDCG@10 with a small neighborhood and a low maximum redistribution rate, whereas Instrument favors a broader neighborhood and stronger redistribution.
Using all other codes as neighbors or the largest redistribution rate does not improve on either dataset's peak.
Together, these curves support controlling neighborhood extent and the amount of supervision or predictive support shared across codes.

\end{document}